# Schmid factor and temperature control of ε martensite evolution in a $Co_{34}Cr_{23}Fe_{25}Ni_{18}$ metastable compositionally complex alloy

Junhua Hou[1,2], Dongpeng Hua[3], Pengfei Qu[4], Weizong Bao[2], Chunyu Dong[2], Sihao Zou[2], Bingnan Qian[2], Xuekun Shang[5], Zhiyuan Liang[5], Xufei Fang[6], Jianjun Li[7], BinBin He[2], Wenjun Lu[2]*

1. *School of Mechatronics Engineering, Harbin Institute of Technology, Harbin 150001, China*
2. *Department of Mechanical and Energy Engineering, Southern University of Science and Technology, Shenzhen, 518055, China*
3. *Department of Mechanical Engineering, City University of Hong Kong, Tat Chee Avenue, Kowloon, Hong Kong, China*
4. *Xi'an Thermal Power Research Institute Co. Ltd., Xi'an 710032, China*
5. *Songshan Lake Materials Laboratory, Dongguan 523808, China*
6. *Institute for Applied Materials, Karlsruhe Institute of Technology, Karlsruhe 76131, Germany*
7. *College of Mechanical and Electrical Engineering, Central South University, Changsha 410083, China*

* Corresponding author: Wenjun Lu (luwj@sustech.edu.cn).

# Abstract

Research on transformation–induced plasticity (TRIP) in compositionally complex alloys (CCAs) has focused on alloy design, but activating specific mechanisms also requires consideration of the Schmid factor and deformation temperature. The effective stacking fault energy model captures the effect of orientation and temperature on twinning but does not predict ε martensitic transformation because it considers only twinning and full dislocation cross slip. The specific roles of Schmid factor and temperature in ε martensite nucleation are not well understood. To investigate this, tensile and compression tests were conducted on a compositionally complex alloy single crystal ($Co_{34}Cr_{23}Fe_{25}Ni_{18}$, wt.%) along the [001] direction at 298 K and 77 K, where the Schmid factor for partial dislocations varies with loading mode. Direct observations show that ε martensite does not form under tensile test at 298 K, but it nucleates at 77 K or under compressive stress. By combining generalized stacking fault energy (GSFE) analysis, molecular dynamics (MD) simulations, and experimental observations, this work links temperature and Schmid factor to dislocation mediated ε martensitic transformation. Schmid factor and temperature influence ε martensite nucleation by modulating the glide behavior of Shockley partial dislocations (SPDs), providing insights into ε martensite formation and guiding microstructure tailoring to improve material properties.

# 1.Introduction

Metastable engineering has become a fundamental strategy of alloy design because it promotes twinning induced plasticity (TWIP) and transformation induced plasticity (TRIP) effects, which enhance material strength and ductility through the dynamic Hall–Petch effect [1–5]. This approach relies on lowering stacking fault energy (SFE) or reducing the face–centered cubic (FCC) stability, which promote the deformation mechanism transitions from full dislocation glide to TWIP and further to TRIP at low SFEs [6–8]. Consequently, compositional control represents the primary method for achieving metastability. For example, increasing the Cr/Ni ratio in $Cr_xMn_{20}Fe_{20}Co_{20}Ni_{40-x}$ high entropy alloys (HEAs) effectively reduces SFE from 69 $mJ/m^2$ to 23 $mJ/m^2$ as Cr content rises from 14% to 26% [9]. Similarly, Liu et al. reported a linear decrease in SFE (38 to 19 $mJ/m^2$) with increasing Co content (15–30 at.%) in $Fe_{20}Co_xNi_{40-x}Cr_{20}Mn_{20}$ HEAs [10]. Si additions also reduce SFE in FCC HEAs [11,12].

Although alloy composition dictates the potential deformation pathways, the Schmid factor critically governs the activation of specific plastic mechanisms. In TWIP steels, twins do not form uniformly across all orientations under large strain [13], highlighting the necessity of considering the Schmid factor for twinning. Extensive research using single crystal tension [14–20] and micropillar compression [21,22] has revealed twinning’s strong orientation dependence. For instance, tension along [001] generally suppresses twinning [23], as the trailing partial dislocation exhibits a higher Schmid factor than the leading partial, favoring full dislocation slip [24]. However, this orientation dependence is not absolute. Deformation twins have been observed in [001] oriented single crystals of equiatomic CoCrFeMnNi high entropy alloys during cryogenic tensile deformation, attributed to reduction of intrinsic stacking fault energy (ISFE) [25]. Therefore, twin nucleation requires consideration of both Schmid factor and deformation temperature. The effective stacking fault energy model, incorporating orientation and temperature effects on ISFE, explains both orientation dependence [16,26,27] and temperature sensitivity of twinning [25].

Similarly, ε martensite transformation (TRIP) is mediated by Shockley partial dislocations (SPDs) slip and depends on Schmid factors and deformation temperature [28,29]. However, the effective stacking fault energy framework cannot fully explain the influence of Schmid factors and temperature on ε martensite formation. This model addresses the transition between twinning and full dislocation cross slip, but not ε martensite transformation directly. Although it incorporates orientation and temperature effects on ISFE, ISFE alone fails to reliably predict twin or ε martensite formation in low–to–medium SFE materials [3,30,31]. Furthermore, the specific roles of the Schmid factor and temperature in triggering martensite are less understood than for twinning [32,33]. These limitations highlight the need for systematic studies to clarify how the Schmid factor and temperature interact during ε martensite formation. Such understanding is vital for optimizing strain hardening and ductility in TRIP–dependent alloys, including metastable high entropy alloys [3,34,35], austenitic stainless steels [36,37], and cobalt–based alloys [38,39].

In this work, a metastable compositionally complex alloy (CCA) single crystal ($Co_{34}Cr_{23}Fe_{25}Ni_{18}$, wt.%) was employed to isolate the effects of Schmid factor and temperature on ε martensite transformation. Tensile and compression tests along [001] were conducted at 298 K and 77 K to probe the roles of Schmid factor and deformation temperature. Microstructural evolution across strain levels was systematically characterized using electron backscatter diffraction (EBSD), electron channeling constant imaging (ECCI), and high resolution scanning transmission electron microscopy (HR–STEM). Direct observations reveal that ε martensite does not form under tensile test at 298 K. In contrast, either lowering the temperature to 77 K or applying compressive stress enables ε martensite nucleation. By integrating generalized stacking fault energy (GSFE) analysis, molecular dynamics (MD) simulations and experimental observations, this work establishes a framework linking temperature and Schmid factor to dislocation–mediated ε martensitic transformation. Crucially, the activation of ε martensitic transformation is governed by the competitive glide of different SPDs rather than by competition between SPDs and full dislocations. Schmid factor and deformation temperature govern ε martensite nucleation by modulating the glide behavior of these partial dislocations. This study advances fundamental understanding of ε martensite formation and enables microstructure control for property optimization.

## 2. Material and method

### 2.1 Materials preparation and microstructure characterization

Single–crystal rods of the $Co_{34}Cr_{23}Fe_{25}Ni_{18}$ (wt.%) were fabricated via Bridgman directional solidification to ensure high crystallinity. The as–grown single crystals were homogenized at 1498 K for 2 h and water–quenched to stabilize the microstructure. Electron backscatter diffraction (EBSD) was employed to confirm the crystallographic orientation of the annealed crystals. Dog–bones shaped tensile specimens (gauge dimensions: $8×3×1$ $mm^3$) and cylindrical compression specimens (3 mm diameter ×6 mm height) were precisely fabricated using electrical discharge machining, aligning their loading axes with the [001] direction. Uniaxial tensile tests (TT) and compression tests (CT) were conducted at 77 K and 298 K using an MTS E45.504 mechanical testing system under a constant strain rate of $10^{-3}$ $s^{-1}$. The strain measurements were performed using a digital image correlation instrument (DIC, Correlated Solution, Inc.), with speckle patterns captured at 1 Hz. Local strain fields were analyzed via VIC–2D software using a subset size of 21 pixels. Tests were conducted up to 30% engineering strain, with representative engineering stress–strain curves provided in Fig. S1.

For microstructural characterization, all specimens were oriented along the {110} surface plane. All specimens were prepared by sequential mechanical grinding (P80–P4000 grit) and polishing with a 50 nm $SiO_2$ suspension. Electron channeling constant imaging (ECCI) was conducted in an Apreo2 S Lovac scanning electron microscopy (SEM) at 25 kV and 3.2 nA to assess deformation substructures. Transmission electron microscopy (TEM) samples were prepared as 3 mm discs, mechanically thinned to ~50 μm, and electro–polished using a 6% perchloric acid solution at -25 °C with an applied voltage of 18 V. Bright field TEM, weak beam dark field (WBDF) imaging and selected area electron diffraction (SAED) were performed using a Talos F200X TEM operating at 200 kV. The WBDF analysis was conducted with the foil normal aligned near $<110>$ zone axis [40] using $2\bar{2}0$ diffraction vectors [41], which enables clear resolution of partial dislocation separation distances. Atomic–resolution images were acquired using a double aberration–corrected FEI Titan Themis G2 microscope operating at 300 kV. High–angle annular dark–field (HAADF) imaging was conducted using a 17 mrad probe convergence angle, with semi–collection angles of 48 to 200 mrad. The *in situ* TEM tension experiments were conducted with a double tilt holder (Bestron INSTEMS–ST), and the sample was fabricated via focused ion beam milling (FIB) on a Helios 600i, with dimensions of 1.8 μm × 0.9 μm × 100 nm.

## 2.2 Atomic simulations

To elucidate the atomistic mechanisms behind the deformation, a series of large–scale molecular dynamics (MD) simulations were conducted. These simulations modeled uniaxial tension and compression in single crystals of the CCA alloy at 298 K and 77 K using the large–scale atomic/molecular massively parallel simulator (LAMMPS) package [42]. Interatomic interactions in the CCA were described by embedded atom method (EAM) potentials. Parameters for cobalt, nickel, chromium and iron were taken from Zhang et al [43]. Atomic configurations were visualized with OVITO software [44]. The simulated model was a single crystal with X–[100], Y–[010] and Z–[001] orientations. A random solid solution of $Co_{34}Cr_{23}Fe_{25}Ni_{18}$ (wt%) was generated by stochastic atom substitution, yielding a 14×5×35 cell with approximately 320 000 atoms as shown in Fig. S2. A larger cell measured 209×70×418 $nm^3$ with about 576,000 atoms was also used to assess size effects. During the tensile and compression process, loading was applied along Z at a strain rate of $5 \times 10^8$ $s^{-1}$. Although this rate is significantly higher than experimental values, strain rates near $10^8$ $s^{-1}$ are widely employed in MD studies and provide deformation mechanisms that agree qualitatively well with experiments [43,45]. Lateral stresses in X and Y were maintained at zero using an NPT ensemble. Periodic boundary conditions were applied in all three directions. Local structure and defects were identified with common neighbor analysis [46] and the dislocation extraction algorithm [47]. In the rendered images, green denotes FCC, blue denotes BCC, red denotes intrinsic stacking faults and white denotes disordered atoms.

## 2.3 GSFE calculation

To compute the GSFE, we built a single crystal model oriented with its X–$[11\bar{2}]$, Y–$[\bar{1}10]$ and Z–[111]. The three–dimensional model had dimensions of 8.9 × 7.7 × 12.6 $nm^3$ and contained about 72,000 atoms. The structure was first relaxed to its minimum energy by conjugate gradient minimization. It then underwent a 100 ps equilibration at zero pressure and target temperature (298 K/77 K) under a Nosé–Hoover NPT ensemble. The GSFE curve of the (111)/[112] slip system was calculated by rigidly moving the upper half along the Z–direction in two processes [43,48]. In the first process, the upper half of the crystal moves 10 steps (each step slides a displacement of $|b|/10$ with b being the Burges vector of this slip system) relative to the lower half, forming an intrinsic stacking fault (ISF) as shown in Fig. S3(a–b). In the second process, the atoms above the black dashed line are assigned as the upper half (Fig. S3(b)), and then the first process is repeated to form a 4–layer ε martensite, as shown in Fig. S3(c). All atoms were then constrained to move only along Z to facilitate rigid shifts of successive {111} planes. These shifts simulated the nucleation of ε martensite. Intermediate configurations were generated between initial and final states, and energy pathways were traced by constrained minimization along the <111>direction [49,50]. Periodic boundary conditions were used in all directions during the above process. The conjugate gradient algorithm was used at each step to minimize the system energy with a stopping tolerance of $10^{-10}$ for the energy and $10^{-10}$ eV $Å^{-1}$ for the force.

# 3. Results

## 3.1 Mechanical properties of [001] oriented single crystal

Fig. 1 presents the true stress–strain curves and strain hardening rate profiles of single crystal specimens subjected to uniaxial tension and compression at 298 K and 77 K. A pronounced tension–compression asymmetry is observed: the tensile yield stress exceeds the compressive yield stress at both temperatures (Table 1). This asymmetry arises from differences in the normal stress on the slip plane and the Schmid factor under loading in tension versus compression [51]. Work hardening rates differ markedly between the loading modes, which indicates distinct deformation mechanisms. The following sections analyze these observations and their implications[16].

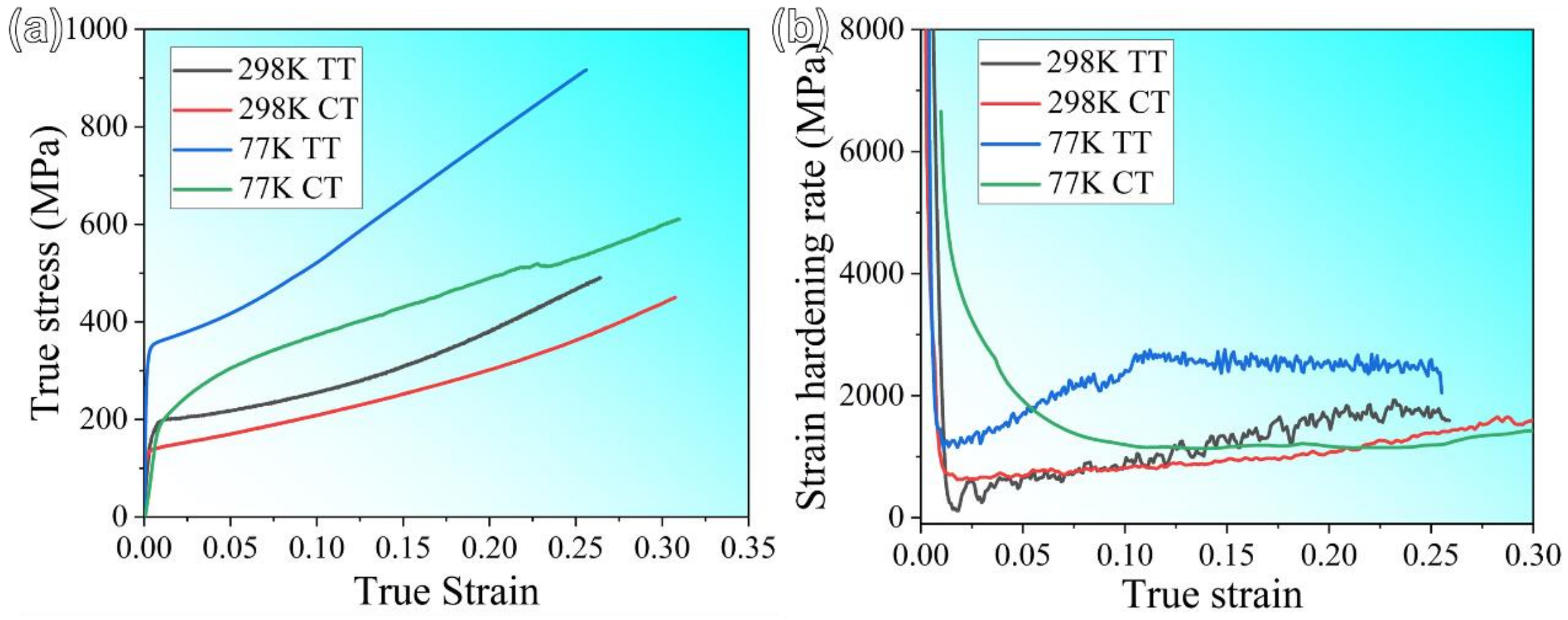

**Fig. 1.** (a) True stress–strain curves of [001] oriented single crystals subjected to compression tests (CT) and tension tests (TT) at 298 K and 77 K. (b) Strain hardening rate via true strain curves.

**Table 1.** Yield strength obtained from tensile tests and compression test at room temperature and 77K.

| Test Temperature | Load Mode | Yield stress |
| --- | --- | --- |
| 298K | Tension | 193±12 MPa |
| | Compression | 137±14MPa |
| 77K | Tension | 348±7 MPa |
| | Compression | 289±12 MPa |

## 3.2 The microstructure evolution under room–temperature deformation

To reveal deformation mechanisms governing distinct strain hardening behaviors under tension and compression, the microstructural evolution of single crystal specimens was analyzed using EBSD at increased strain levels (~2%, ~10%, and ~30%).

The IPF overlaid on image quality maps reveals some deformation substructures developed with increase of the applied strain (Figs. 2(a–c)). Corresponding phase maps (Figs. 2(d–f)) reveal no detectable phase transformation during tensile deformation at room temperature, even at 30% strain, where the microstructure is characterized solely by slip bands. In contrast, compressive deformation is dominated by ε martensitic formation, as evidenced by phase evolution (Figs. 2(g–l)). At compressive strains of ~2% and ~10%, the microstructure is dominated by the γ phase, similar to the tensile case. However, area fractions of ε martensite reach ~40% at ~30% compressive strain (Fig. (2l)). This marked difference demonstrates a strong dependence of ε martensitic transformation on loading mode during plastic deformation.

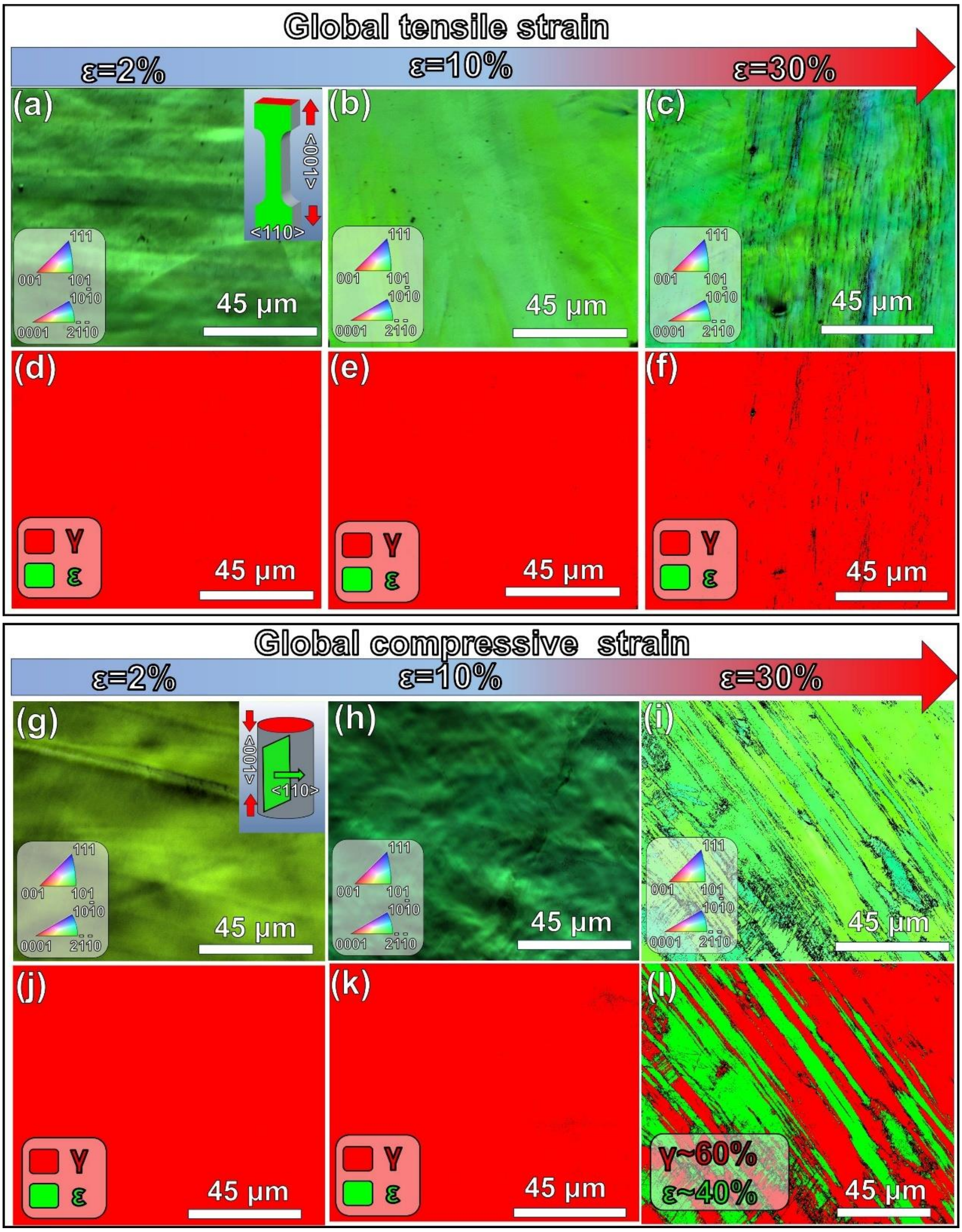

**Fig. 2.** EBSD IPF and phase maps of CCA single crystals tested under uniaxial tension and compression. The tests were conducted at room temperature to engineering strains of 2%, 10%, and 30%. IPF maps of tensile samples at (a): 2%, (b): 10%, and (c): 30%. (d–f) Corresponding phase maps of the tensile samples, showing no obvious phase transformation with increasing strain. (g–i) IPF maps of compressive samples at strains of (g) 2%, (h) 10%, and (i) 30%. (j–l) Corresponding phase maps of the compressive

samples, indicating the introduction of ε martensitic transformation as compressive strain increases (~40% fraction at 30% strain).

To elucidate the influence of loading mode on plastic deformation mechanisms, ECCI and HAADF–STEM were employed to investigate microstructure evolution in a [001] oriented single crystal under uniaxial tensile strain and compressive strain. Fig. 3 presents the microstructural evolution with applied tensile strain increasing. At 2% strain, gliding of full dislocations and extended intrinsic stacking faults (ISFs) dominate the deformation (Fig. (3a)).

HAADF–STEM imaging (Figs. (3b–d)) confirms ISFs, with atomic–resolution analysis revealing an …ABCACABC… stacking sequence (Fig. 3(d)). Increasing strain to 10% triggers a significant rise in dislocation density (Fig. 3(e)), while ISFs persist (Figs. 3(f–h)). By 30% strain, dislocation density increases further (Fig. 3(i)). Atomic–scale imaging demonstrates ISFs do not transform into nanotwins or ε martensite (Fig. 3(l)). Neither HAADF–STEM nor diffraction pattern (inset in Fig. 3(j)) analysis detects deformation twinning or ε martensite formation. These results demonstrate that, under room–temperature tensile test, plasticity is dominated by dislocations and ISFs rather than by twinning or martensitic transformation.

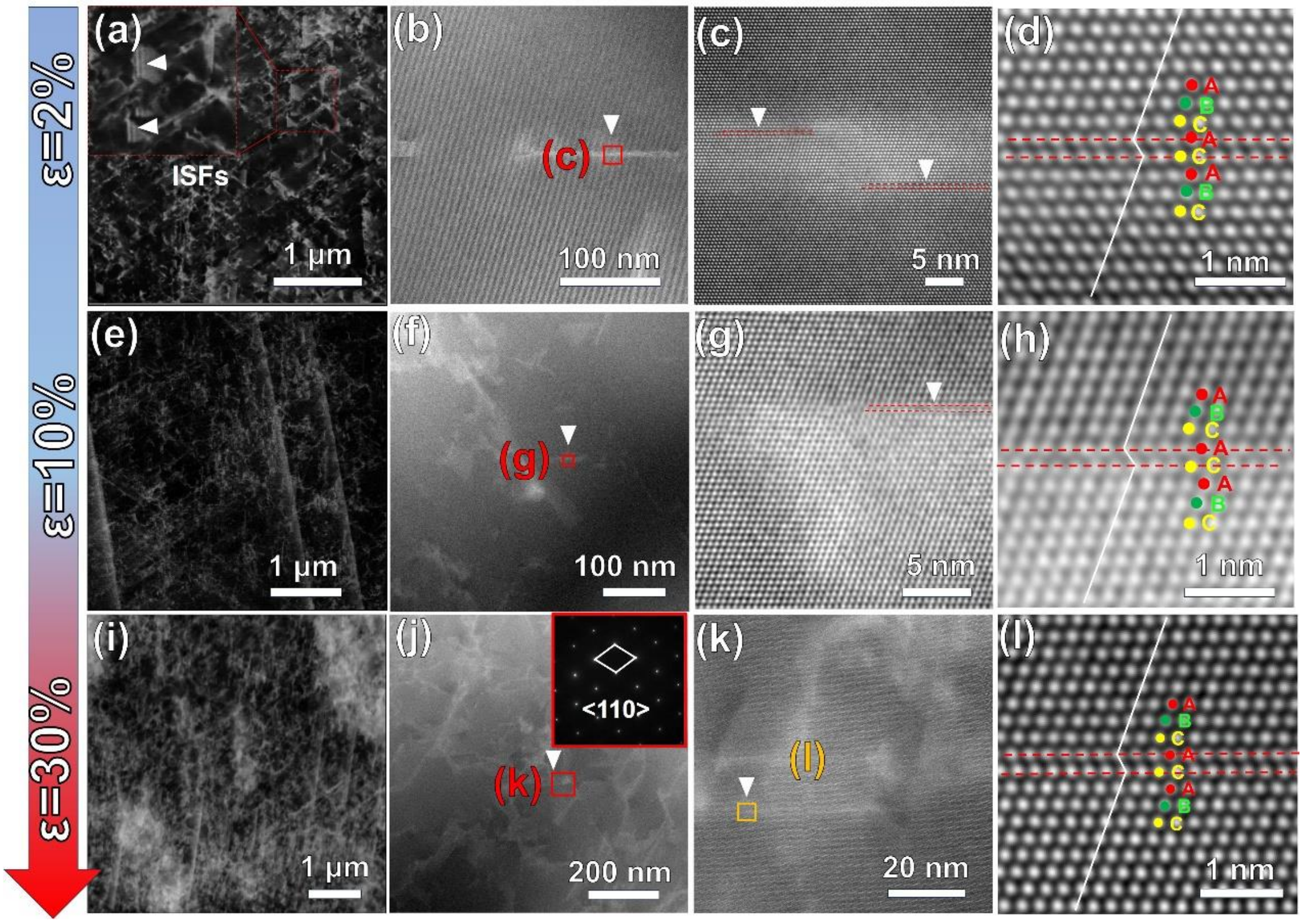

**Fig. 3.** Microstructural characterization of single crystal CCA during room temperature macroscopic tensile testing at engineering strains of 2%, 10%, and 30%. (a) ECC image showing ISFs. (b–d) HAADF–STEM images at progressively higher magnifications confirming the stacking faults. (e) ECC images showing the dislocation structures at 10%. (f–h) HAADF–STEM images at multiple magnifications confirming the ISFs. (i) ECC image showing dense dislocations structures at strain of 30%. (j–l) HAADF–STEM images at different magnifications confirm the ISFs at strain of 30%.

To corroborate this finding at macroscale, we further performed an *in situ* TEM tensile test on a [001] oriented single crystal CCA. Fig. 4(a)shows the fractured specimen overview. The enlarged view adjacent to the fracture surface (Fig. 4(b)) reveals no banded structures. Corresponding SAED patterns (Fig. 4(c)) confirms a single FCC phase without twinning or ε martensite signatures, consistent with Fig. 3(g). Higher magnification images highlight a microstructure composed exclusively of dislocations (Fig. 4(d)) and ISFs (Figs. 4(e–f)). Together, these experiments establish that full dislocations and ISFs govern room–temperature tensile deformation in a [001] single crystal.

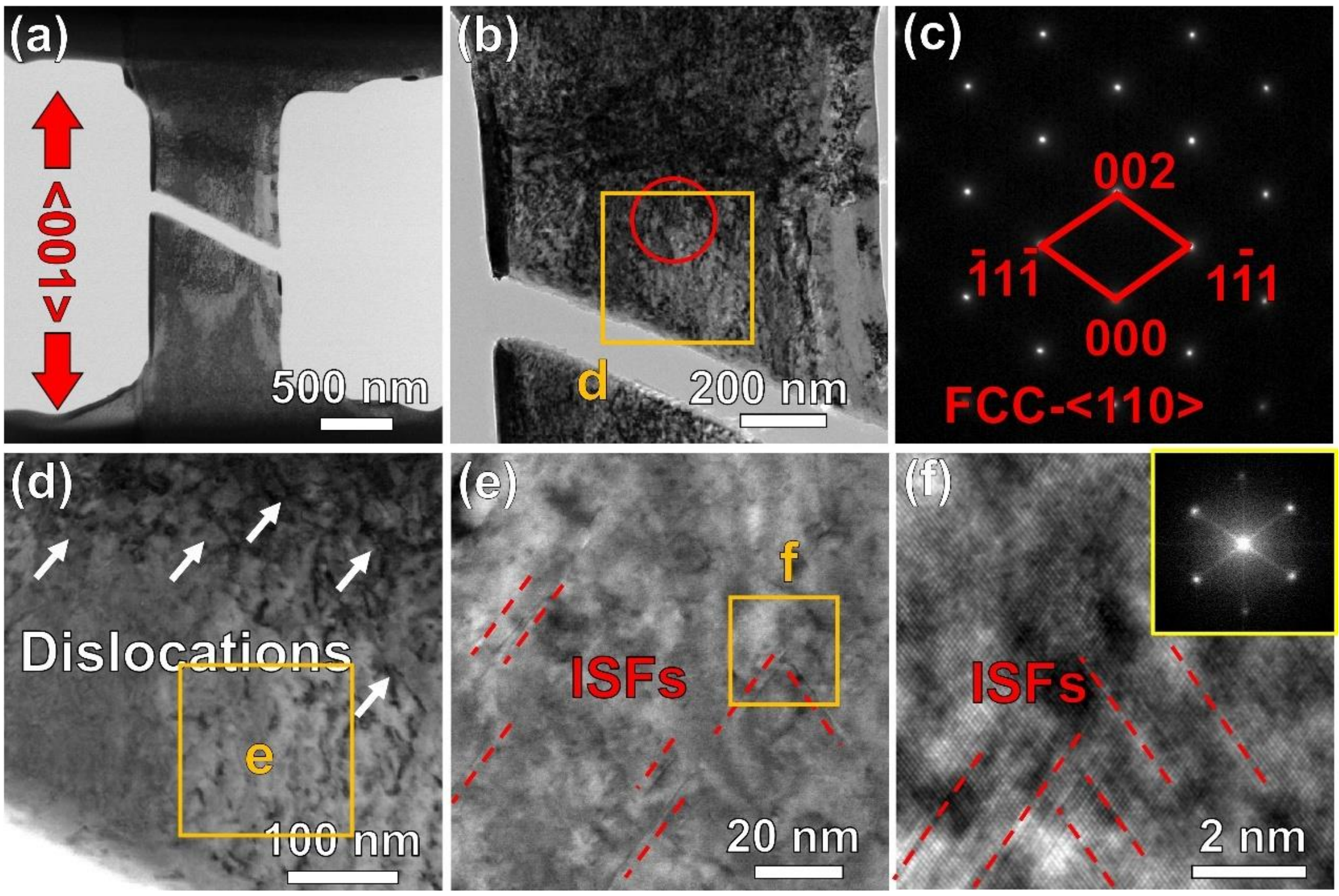

**Fig. 4.** *In situ* TEM tensile results of a [001] oriented single crystal CCA at 298 K. (a) Low magnification BF–TEM image of the specimen after tensile fracture. (b) Enlarged view near the fracture surface. (c) Corresponding SAED pattern. (d) Dislocation structures within the region marked in panel (b). (e) High–magnification image highlighting ISFs in (d). (f) HR–TEM images of ISFs with corresponding FFT (Fast Fourier Transform) patterns.

Fig. 5 shows the evolution of deformation substructures under progressive compressive strain. At 2% strain, full dislocation gliding and ISFs are observed (Figs. 5 (a–d)), similar to tensile deformation. By 10% strain, ECCI imaging reveals ε martensite lath formation. HAADF–STEM further confirms the nucleated ε martensite with thicknesses of ~5 nm. These sub–50 nm dimensions explain why EBSD phase mapping could not detect this phase at 10% strain (Fig. 2(k)). At 30% strain, ε martensite thickens significantly (Figs. 5(i–k)), while forming ε/γ lamellae governed by the Nishiyama–Shoji (N–S) orientation relationship: $\{111\}_{\gamma}//(0001)_{\varepsilon}$ $<110>_{\gamma}//<11\bar{2}0>_{\varepsilon}$ (Fig. 5(l)) [52].

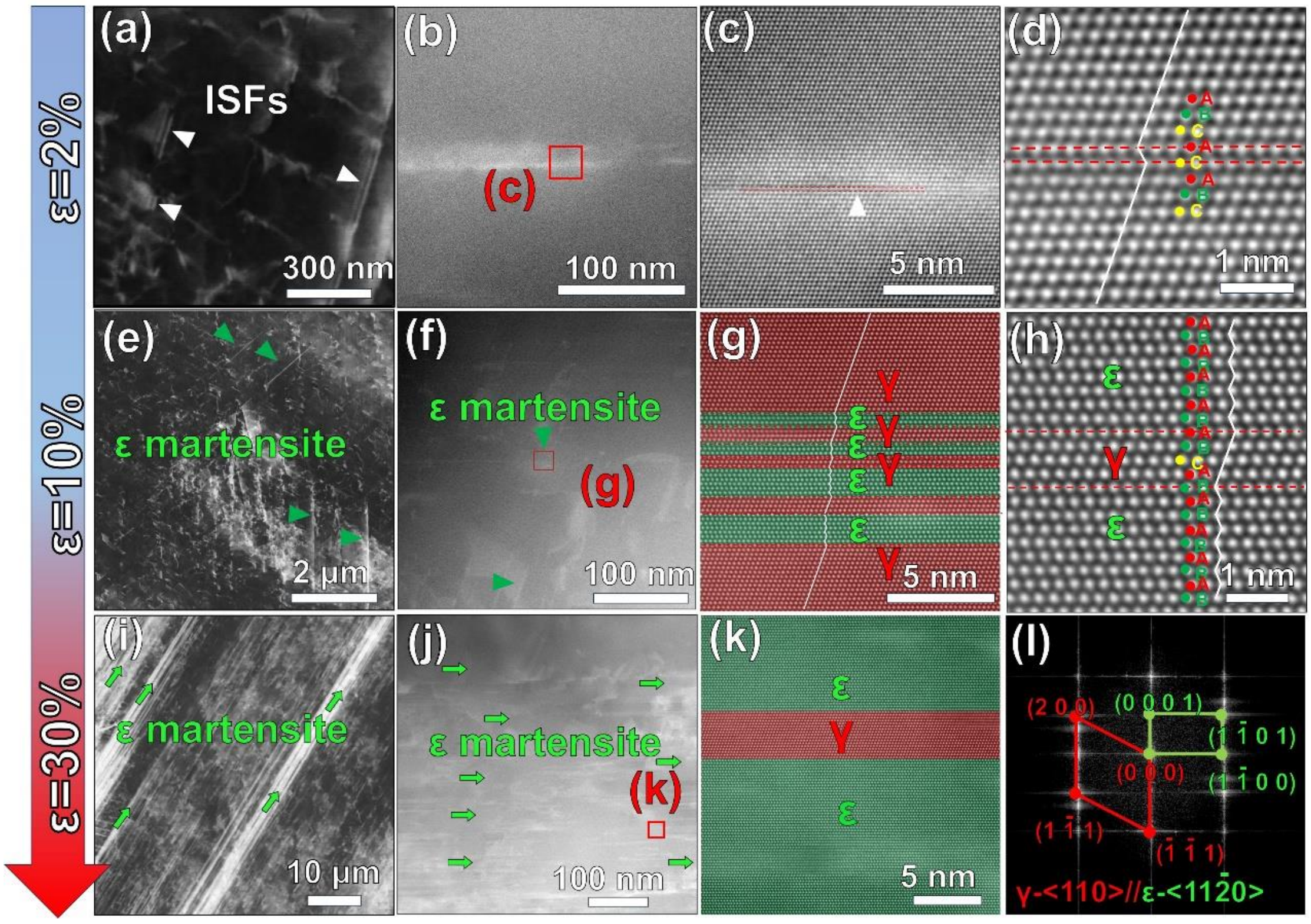

**Fig. 5.** Microstructure evolution in a [001] oriented CCA single crystal during macroscopic compression at room temperature. (a) ECCI image at 2% strain showing the ISFs. (b–d) HAADF–STEM images at varying magnifications confirming the presence of ISFs. (e) ECCI image at 10% strain displaying ε martensite laths. (f–g) HAADF–STEM images at different magnifications illustrating ε martensite laths nucleation. (h) Atomic–resolution HAADF–STEM image depicting stacking sequences of ε martensite and γ phase. (i) ECCI image at 30% strain showing ε martensite growth. (j–k) HAADF–STEM images different magnifications confirming the coexistence of ε martensite and γ phase. (l) Corresponding FFT patterns verifying the $[110]_{\gamma}//[11\bar{2}0]_{\varepsilon}$ orientation relationship.

### 3.3 The ε martensitic transformation during cryogenic–temperature deformation

To evaluate the temperature effect on the ε martensitic transformation, macroscopic tensile and compressive tests were performed at 77 K. Fig. 6 presents the microstructures from tensile specimens. At 2% strain, the microstructures consist of the γ single phase as shown in Figs. 6(a) and (d). The ECCI image (Fig. 6(g)) reveals the deformation governed by the full dislocation slip and ISFs. When strain increases to 10%, ε martensite appears, accounting for roughly 5% of the area (Figs. 6(b), (e), and (h)). At 30% strain, the ε martensite area fraction rises to 17%, exhibiting three variants due to multiple slip system activation (Figs. 6(c), (f) and (i)). These cryogenic deformation microstructures are notably distinct from those observed at room temperature. Specifically, ε martensitic transformation, entirely suppressed during room–temperature tensile loading (Figs. 2–5), clearly occurs under cryogenic tensile conditions.

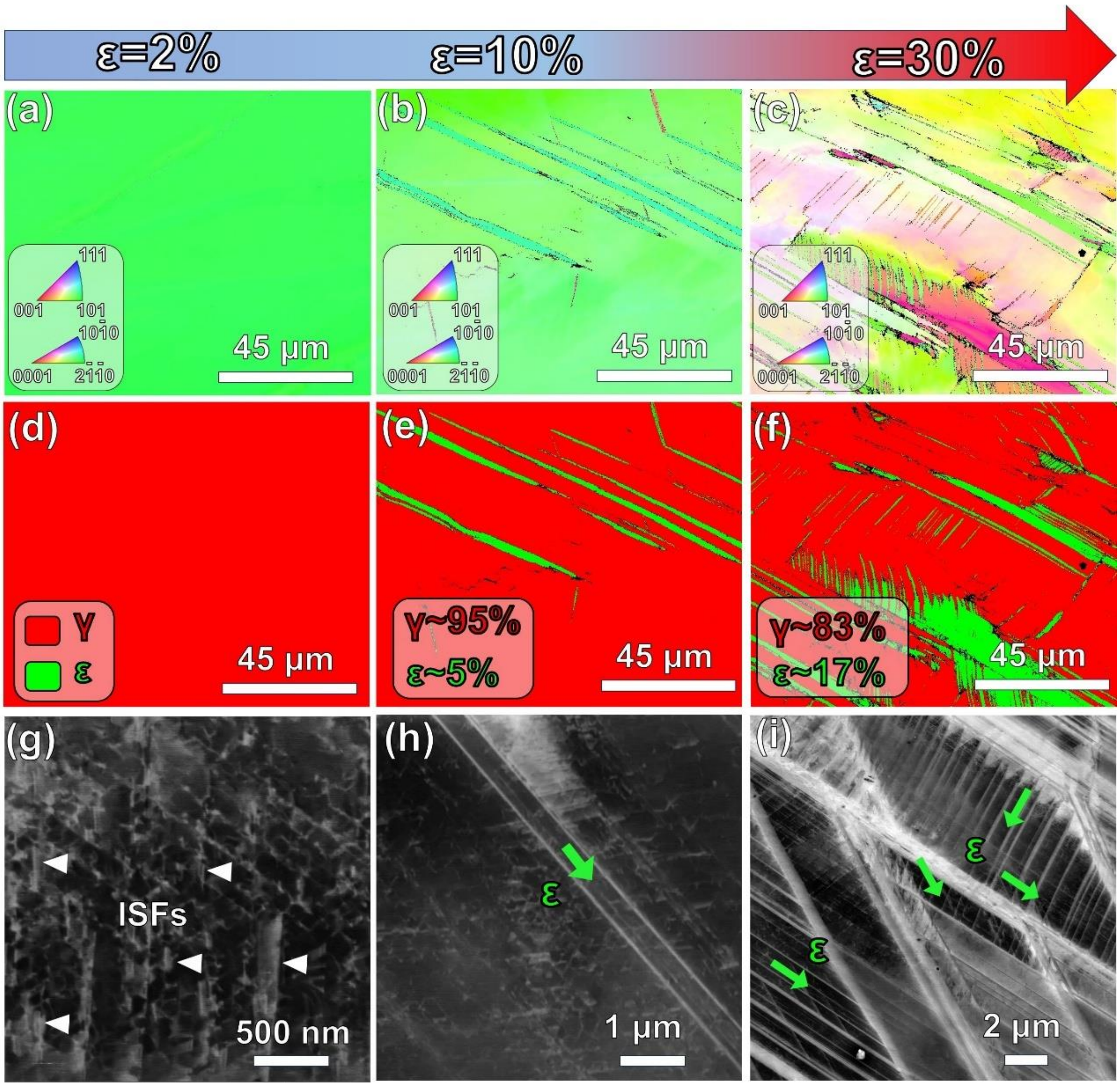

**Fig. 6.** Microstructural evolution of single crystal CCA during the macroscopic tensile test at 77 K. (a–c) IPF maps showing the progression of microstructural changes at strain levels: (a) ε=2%, (b) ε=10%, (c) ε=30%. (d–f) Corresponding phase maps

showing a gradual increase in ε martensite area fraction with increasing strain, estimated at ~0, 5%, and 17% for ε =2%, 10%, and 30%, respectively. The corresponding ECCI images show the deformation microstructures under different stain: (g) 2%, (h) 10% and (i) 30%.

In contrast, compression testing at 77 K significantly enhances ε martensite formation. At 2% strain, full dislocations and ISFs dominate the deformation microstructures (Figs. 7(a), (d) and (g)). As strain rises to 10%, ISFs transform into ε martensite, with volume fraction growing to 10.7%, forms alternating ε/γ lamellae (Figs. 7(b), (e) and (h)). By 30% strain, ε martensite occupies 90% of the area (Figs. 7(c), (f) and (i)). Table 2 compiles these martensite fractions under all tested conditions, highlighting the combined effects of temperature and loading mode on the transformation.

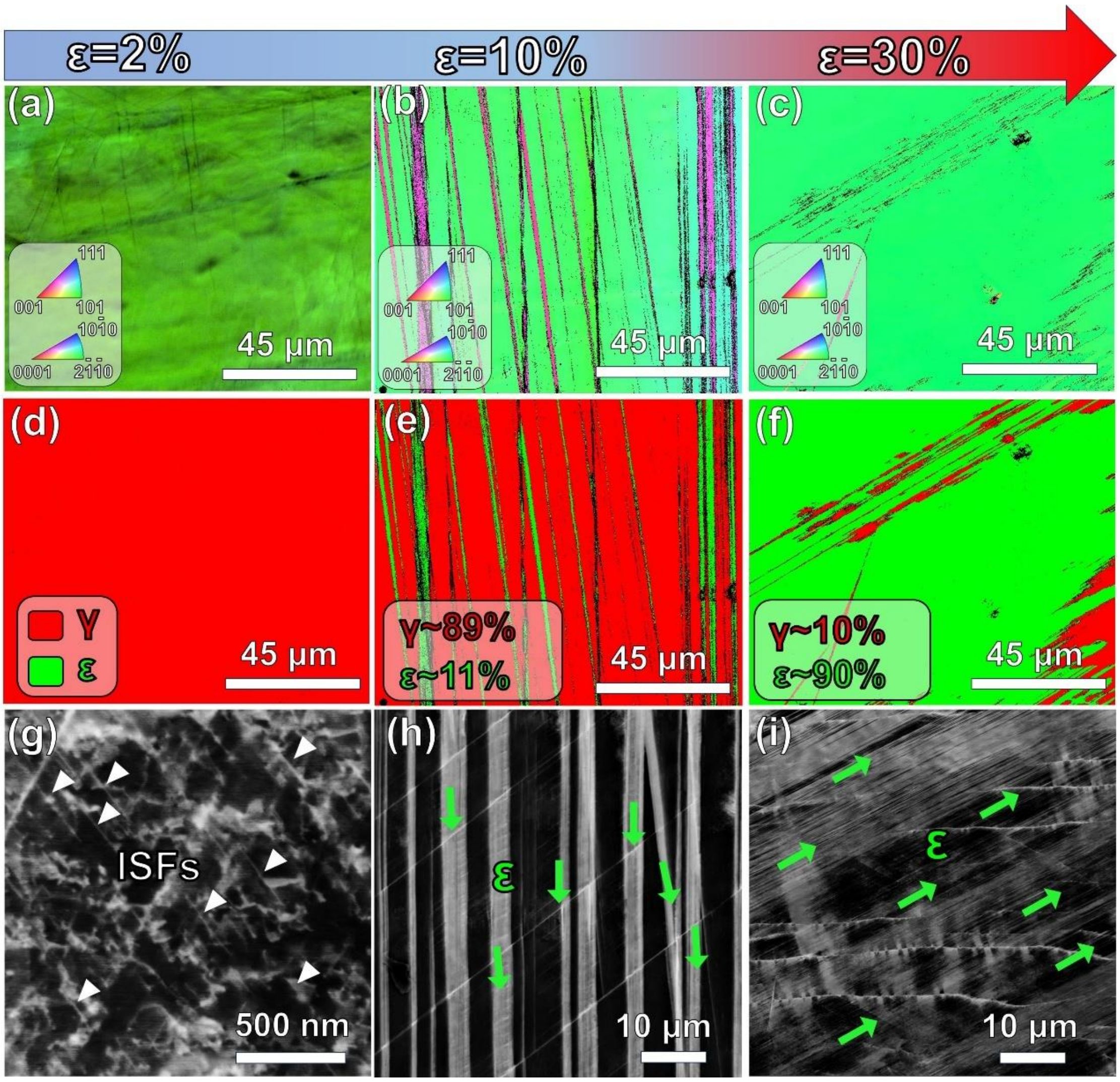

**Fig. 7.** Microstructural evolution of single crystal CCA during macroscopic compression test at 77 K. (a–c) IPF maps overlaid with image quality (IQ) maps, showing the microstructural development at strain levels: (a) $\varepsilon=2\%$, (b) $\varepsilon=10\%$, (c) $\varepsilon=30\%$. (d–f) Corresponding phase maps illustrating the gradual increase in ε martensite area fraction as strain is applied, with ε occupying approximately 0, 10%, and 90% at $\varepsilon=2\%$, 10%, and 30%, respectively. (g–i) ECCI images acquired under different strain conditions: (g) 2%, (h) 10%, and (i) 30%, highlighting the associated microstructural features in greater detail.

**Table 2.** The area fraction of ε martensite in deformation microstructures under different deformation conditions.

| Temperature | Loading type | Applied strain | | | |
| --- | --- | --- | --- | --- | --- |
| | | | 2% | 10% | 30% |
| 298 K | Tension | Area fraction of ε | 0 | 0 % | 0 |
| | Compression | | 0 | 0 % | 50% |
| 77 K | Tension | | 0 | 5 % | 17 % |
| | Compression | | 0 | 11% | 90 % |

### 3.4 The SPDs mediated nucleation process of ε martensite

To investigate the effects of temperature and loading conditions on ε martensitic transformation, atomic–resolution HAADF–STEM imaging was utilized to analyze the initial nucleation of ISF and its subsequent evolution into ε martensite (Fig. 8). 30° SPDs, marked "⊥", characterized by Burgers vectors $b=1/6[2\bar{1}\bar{1}]$, govern this process. The glide of a leading SPD on secondary {111} planes sequentially alters stacking sequence from B→C→A, which forms an ISF with the configuration ...ABCACABC... (Fig. 8(a)). The transition to ε martensite occurs when additional SPDs (ε partials), possessing identical Burgers vectors, glide on every alternate {111} plane (Fig. 8(b)). For example, a new SPD (ε partial dislocation) nucleation on the fourth plane (B layer) converts B→C, transforming ISF to 4–layer ε martensite. Subsequent new SPD nucleation (ε partial dislocation) on the sixth plane expands it to 6–layer martensite. Critically, ε transformation requires SPDs (ε partial dislocations) nucleation on every other (111) plane adjacent to the ISF. However, when trailing partials (90° partials, $b=1/6[11\bar{2}]$) follow leading partials on the same plane, full dislocation ($b=1/2[\bar{1}01]$) slip occurs (Fig. 8(c)). Consequently, temperature and loading modes influence ε martensitic transformation versus full slip by modifying trailing partials’ and ε partial dislocations’ behavior.

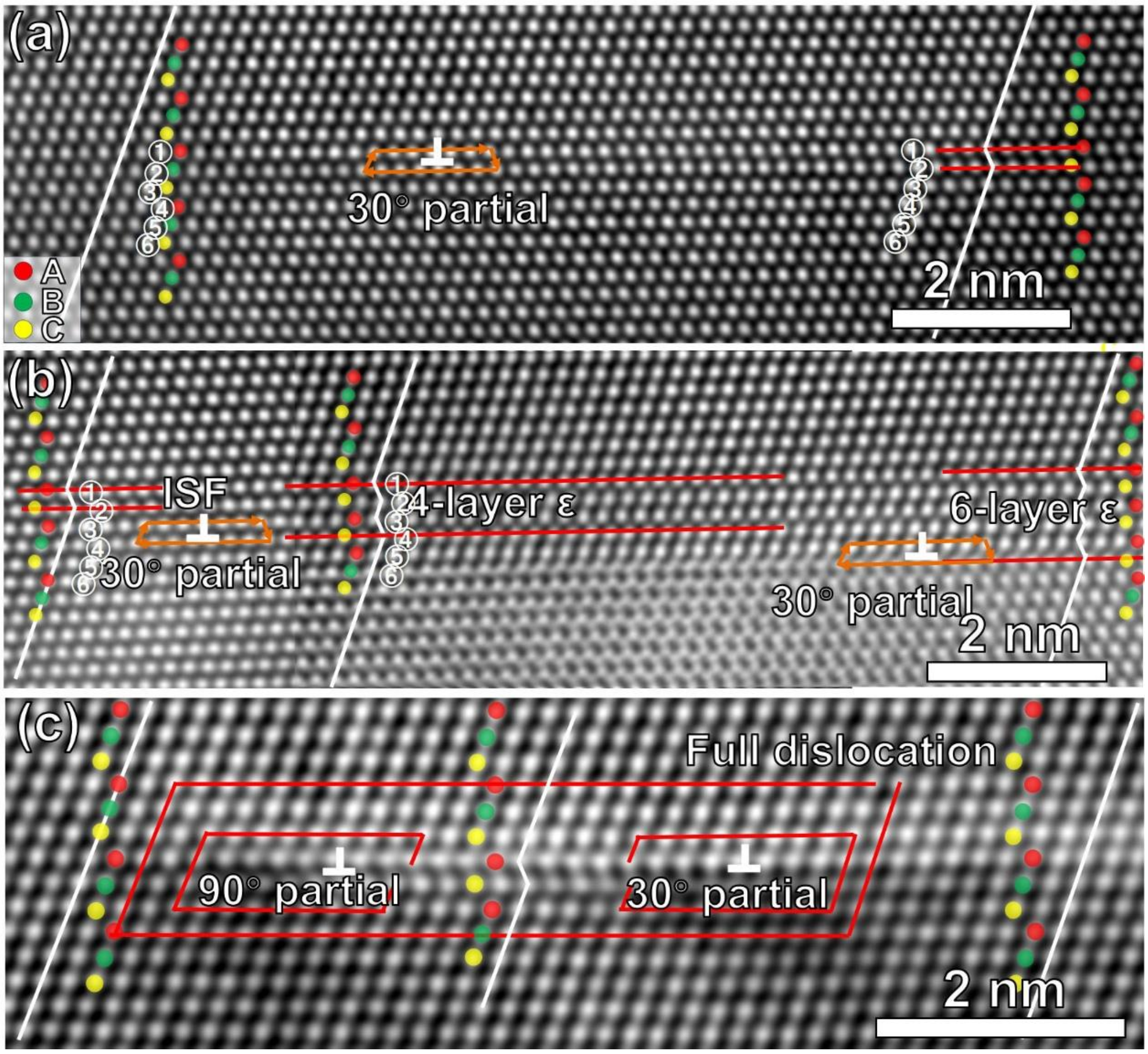

**Fig. 8.** HR–STEM of room-temperature compression showing ISF nucleation and its transition to ε martensite via 30° SPDs slip on {111} planes: (a) ISF nucleation, (b) ISF growth into ε martensite, (c) Full dislocation slip from trailing partial following leading partial.

## 3.5 MD simulation of dislocations activity under tensile and compressive loading at 298 K and 77 K

Large–scale MD simulations further elucidate atomic–scale deformation mechanisms in a [001] single–crystal CCA under varied loading. Fig. 9 presents sequential snapshots showing microstructural evolution, including atomic configurations and SPDs activity. Prior to any deformation, the crystal is free of defects (Fig. 9(a)). At 9% tensile strain (Fig. 9(b)), successive SPDs glide on two {111} planes form an ISF network. Newly nucleated SPDs glide on additional {111} planes, indicated by arrows, forming further ISFs rather than nucleating ε martensite near existing ISFs. Consequently, ISF formation dominates plastic deformation under tension, consistent with experimental results (Fig. 3). Conversely, during compression (Figs. 9(d–f)), newly nucleated SPDs glide on {111} planes adjacent to ISFs, facilitating ε martensite nucleation. This ε martensitic transformation consequently dominates the compressive response, matching experimental data (Fig. 5). Similarly, in tensile tests conducted at 77 K, as depicted in Figs. 9(g–i), the ISFs transform into ε martensite as the strain increases. Critically, the formation of multiple ε martensite variants occurs due to the activation of several slip systems, in agreement with the experimental observations in Fig. 6. Under compression at 77 K, ε martensitic transformation is more readily activated, with ε martensite observable at 9% strain, as seen in Figs. 9(j–k). With increasing strain, ISFs convert to ε martensite, accompanied by SPDs slip, as shown in Fig. 9(l). This simulation result agrees with experimental data presented in Figs. 3–8. Additional details of each transformation process are provided in Figs. S4–S7. To evaluate the potential influence of model dimensions, we conducted simulations with a larger model under tension and compression conditions at 298 K. The mechanical responses and resulting microstructures were consistent with those from the smaller model, as presented in Fig. S8. This consistency confirms that the key deformation phenomena reported here are robust and not significantly affected by sample size [40].

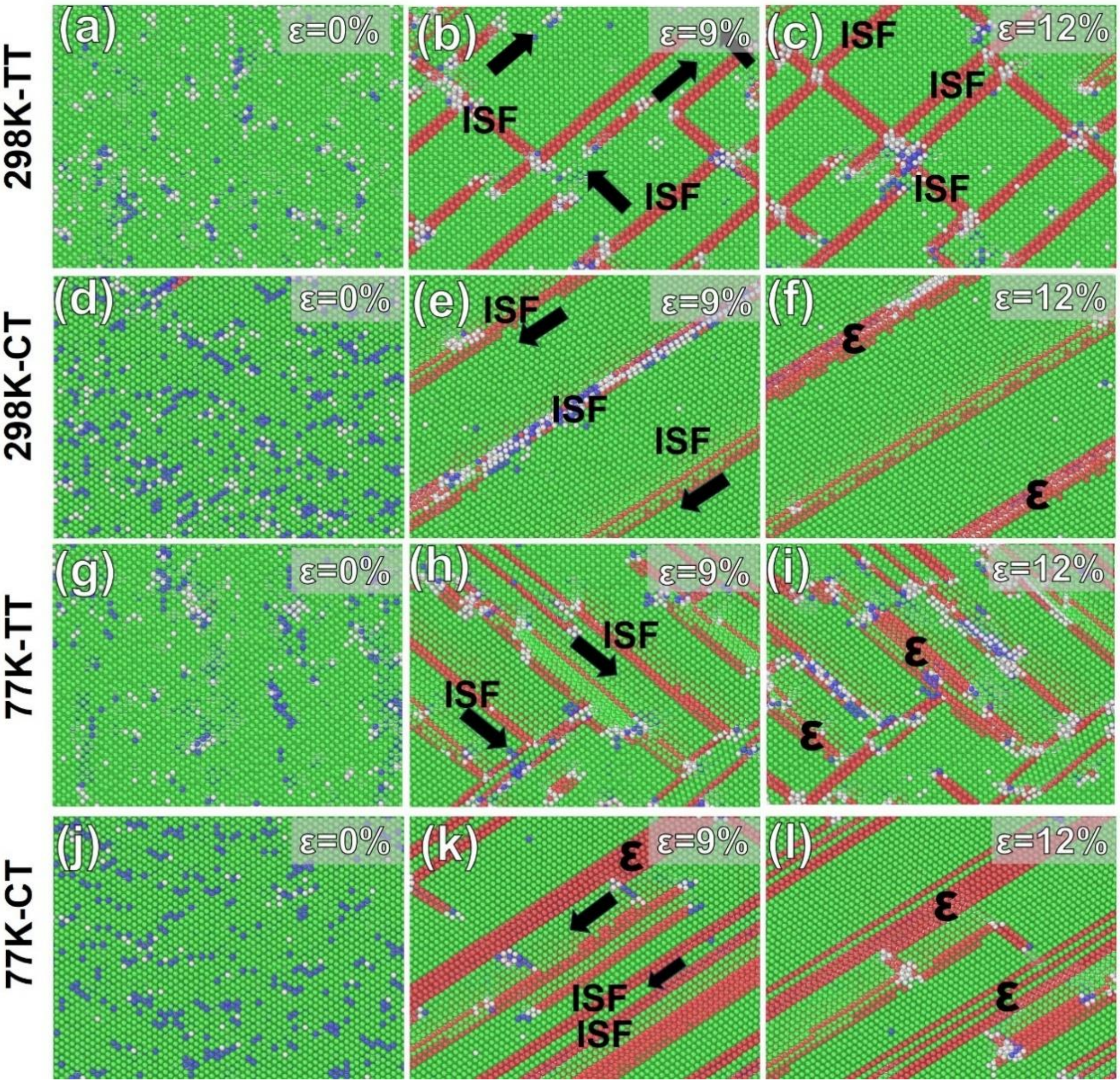

**Fig. 9.** Atomistic simulation of a [001] oriented CCA single crystal subjected to uniaxial tension and compression at 298 K and 77 K. (a–c) Under tension at 298 K, plastic deformation is dominated by ISFs. (d–f) Under compression at 298 K, ε martensitic transformation governs the plastic response. (g–i) Under tension at 77 K, ε martensitic transformation prevails. (j–l) Under compression at 77 K, ε martensitic transformation remains dominant.

## 4.Discussion

Experimental results reveal pronounced tension–compression asymmetry in ε martensitic transformation (Figs. 2–7). Under identical strains at room temperature, [001] single crystals did not develop ε phase during the tensile test but a substantial ε phase under compression. This asymmetry becomes more pronounced at 77 K, where compressive loading produces a higher martensite fraction than tensile loading at the same strain. To uncover the origin of this behavior, the underlying dislocation behaviors and corresponding energy landscape were analyzed.

## 4.1 Origin of tension–compression asymmetry in martensitic transformations

The loading mode plays a critical role in ε martensite nucleation during room–temperature deformation of the single–crystal CCA by governing the glide of different partial dislocations. To elucidate distinct behaviors of trailing partial dislocations and ε partial dislocations, the nucleation energies of these dislocations are evaluated using GSFE. The GSFE curve represents the energy cost of rigidly shifting two semi–infinite blocks of crystal on a (111) plane along a $[11\bar{2}]$ direction [53]. This energy profile directly governs SPDs movement on {111} planes and determines the minimum energy for ISF and 4–layer ε martensite formation [54]. The glide of dissociated or isolated partial dislocations during plastic deformation is controlled by specific energy barriers: $\gamma_{isf}$ (the intrinsic stacking fault energy), $\gamma_{usf}$ (the unstable stacking fault energy), and $\gamma_{uhcp}$ (the unstable HCP fault energy) [3]. The resulting microstructure under tensile or compressive loading reflects a competition between ε martensitic transformation and full dislocation slip. This competition depends on whether a leading partial dislocation is followed by an ε martensite partial (enabling transformation) or a trailing partial (enabling full dislocation slip).

The nucleation barrier for a leading partial dislocation is $\gamma_{usf}$. For a trailing partial dislocation, it is $\gamma_{usf}–\gamma_{isf}$. The difference $\gamma_{hcp}–\gamma_{isf}$ represents the barrier for ε martensite partial nucleation [55].The critical stress required to emit a partial dislocation can be obtained from the maximum slope of the GSFE curve between the origin and $\gamma_{usf}$, i.e., $\sigma = \alpha\gamma_{usf} / b_p$ ,where $\alpha \approx \pi$ is a geometric factor, $b_p$ is the Burgers vector of the partial dislocation [55,56]. The critical shear stresses required to overcome these barriers and emit partial dislocations are given by Equations (1) to (3) for leading partials, trailing partials, and ε martensite partials, respectively [55,56]:

$$\tau_{\text{leading}} = \pi\gamma_{\text{usf}} / b_p \tag{1}$$

$$\tau_{\text{trailing}} = \pi(\gamma_{\text{usf}} - \gamma_{isf}) / b_p \tag{2}$$

$$\tau_{\varepsilon\,\text{partial}} = \pi(\gamma_{\text{uhcp}} - \gamma_{\text{isf}}) / b_p \tag{3}$$

Consequently, the competition between ε martensitic transformation and full dislocation slip depends on the relative applied stresses for ε martensite partials versus trailing partials. It should be noted that GSFE curves obtained from MD reflect the conditions of those simulations. MD simulations are inherently conducted at picosecond timescales and employ extremely high strain rates, typically ranging from $10^{8}$ $s^{-1}$ to $10^{11}$ $s^{-1}$, which vastly exceed the experimental strain rates often around $10^{-3} s^{-1}$[57]. As a result, stress–strain curves from MD are reported in gigapascals, much larger than the megapascals seen experimentally [58,59]. Fig. S9 provides an example of stress–strain curves from MD for single crystals under room–temperature tension and compression, demonstrating stresses in the gigapascal range. Therefore, the critical shear stresses derived from GSFE curves obtained via MD inherently reflect these simulation conditions and cannot be directly equated to the stresses required for dislocation nucleation under experimental conditions.

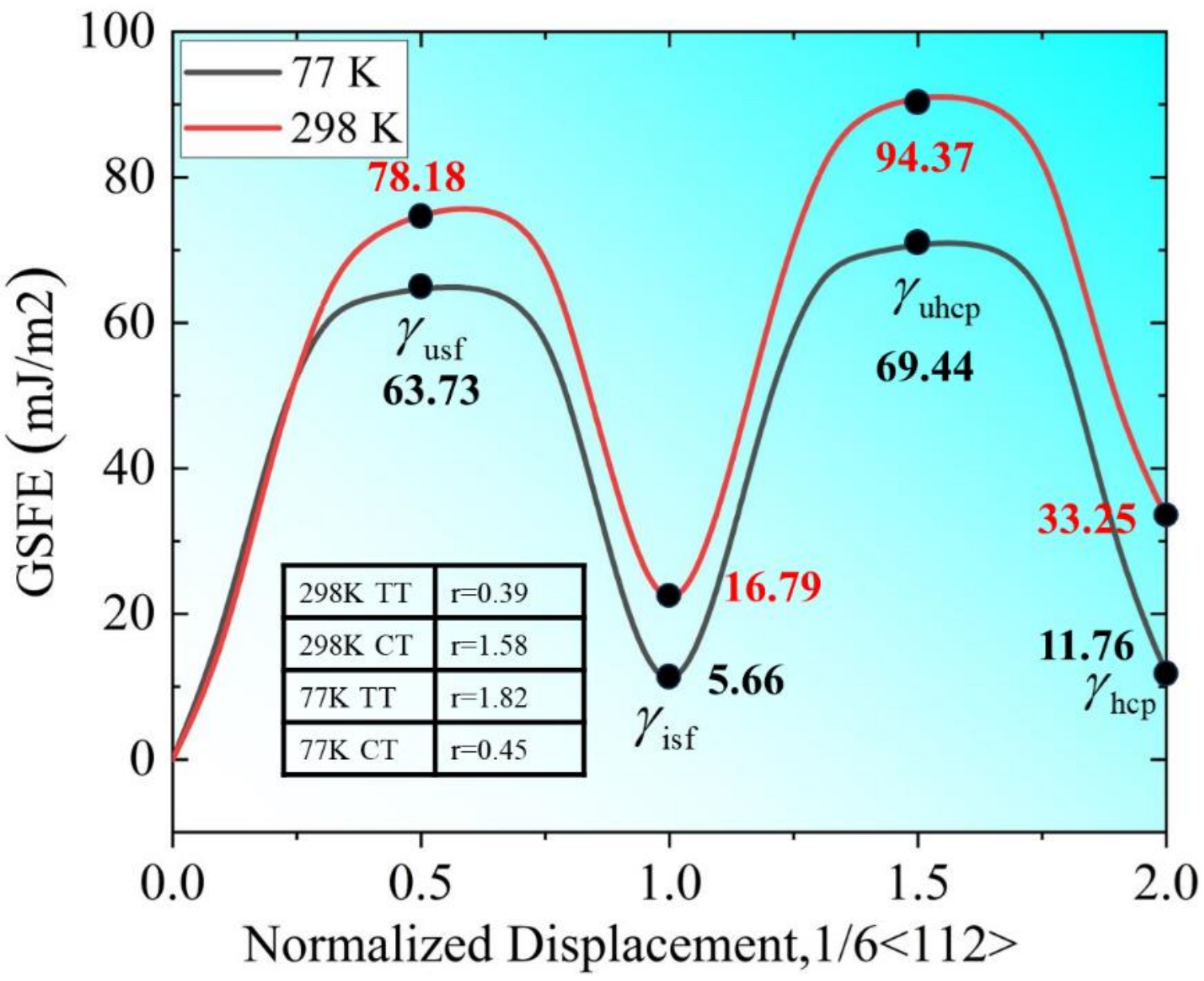

**Fig. 10.** The generalized stacking fault energy (GSFE) curves for ε martensite

nucleation at 298 K and 77 K.

During uniaxial stress deformation, the effective stress on each system is reduced by its Schmid factor. Under [001] tensile loading, Schmid factors (S) for trailing partials and ε martensite partials are 0.47 and 0.24 respectively (Supplementary Tables S3). These values reverse to 0.24 and 0.47 under compressive loading, respectively. Thus the effective nucleation stresses become [24]:

$$\overline{\sigma}_{\text{trailing}} = \pi(\gamma_{\text{usf}} - \gamma_{isf}) / (b_p \times S_{\text{trailing}}) \tag{4}$$

$$\overline{\sigma}_{\varepsilon\,\text{partial}} = \pi(\gamma_{\text{uhcp}} - \gamma_{\text{isf}}) / (b_p \times S_{\varepsilon\,\text{partial}}) \tag{5}$$

$$r = \overline{\sigma}_{\text{trailing}} / \overline{\sigma}_{\varepsilon\,\text{partial}} \tag{6}$$

The ratio $r$ serves as a quantitative parameter by comparing relevant energy barriers. A higher $r$ value indicates that ε martensite partials nucleation requires a lower applied stress than trailing partial, favoring martensitic transformation. MD simulations determined GSFE curves at 298 K and 77 K, which were used to calculate $r$ (Fig. 10; Supplementary Tables S1–S2). At room temperature deformation, the $r=0.39$ under tensile loading, significantly lower than that under compressive loading ($r=1.58$). Consequently, tensile deformation at room temperature favors the nucleation of trailing partial dislocations over ε martensite partial dislocations. This leads to plastic deformation dominated by stacking faults and full dislocations, with no ε martensite formation, as shown in Fig. 3. In contrast, compressive loading at room temperature reduces the energy barrier for ε martensite partial dislocations, resulting in a deformation process dominated by ε martensitic transformation (Fig. 4). Similarly, low–temperature compression also exhibits enhanced martensitic transformation compared to tension (Figs. 5–6).

## 4.2 The influence of deformation temperature on partial dislocation motion

Under cryogenic conditions, ε martensitic transformation occurs more easily than at ambient temperature, leading to an elevated work hardening rate. To clarify this behavior, we conducted a detailed analysis of how temperature alters partial dislocation mobility and thereby controls the transformation mechanism. The unstable stacking fault energy ($\gamma_{usf}$) defines the barrier for leading partial nucleation and ISF formation, while the difference between $\gamma_{usf}$ and the $\gamma_{isf}$ represents the energy barrier for trailing partial emission. A substantial $\gamma_{usf}$-$\gamma_{isf}$ difference or $\gamma_{isf}/\gamma_{usf}$ a low ratio favors the development of wide stacking faults [3,31]. The unstable HCP stacking fault energy ($\gamma_{uhcp}$) quantifies the resistance to transforming an ISF into a 4–layer ε martensite structure. ε martensite grows by nucleating additional partials on every second {111} plane. Thus, the likelihood of ε martensite formation requires consideration of both the $\gamma_{isf}/\gamma_{usf}$ and $\gamma_{usf}/\gamma_{uhcp}$ ratios. The $\gamma_{isf}/\gamma_{usf}$ ratio reflects the energy barrier for dislocation slip, while the $\gamma_{uhcp}/\gamma_{usf}$ ratio corresponds to the barrier for martensite formation. The nucleation of ε martensite depends on the competition between two energy barriers: one for nucleating the trailing partial dislocation, which eliminates the stacking fault, and another for emitting a second leading partial dislocation (ε partial) on an adjacent plane to start ε martensite growth. Thus, ε martensite formation is favored when a large $\gamma_{usf}/\gamma_{uhcp}$ ratio lowers the ε nucleation barrier and a small $\gamma_{isf}/\gamma_{usf}$ ratio sustains wide stacking faults.

MD results (Fig. 10) indicate that $\gamma_{isf}$, $\gamma_{usf}$, $\gamma_{uhcp}$ and $\gamma_{hcp}$ decrease at 77K. The $\gamma_{isf}/\gamma_{usf}$ ratio falls from approximately 0.215 at 298 K to 0.089 at 77 K, predicting wider stacking faults at lower temperature. Weak beam dark field micrographs confirm this trend by measuring partial dislocation separations of about 15 nm at 298 K and 29.3 nm at 77 K (Fig. 11). Fitting these separations with the theoretical model (Equation 6) [20,41,60–62] calculated $\gamma_{isf}$ values of $14.3 \pm 2.2$ $mJ/m^2$ at 298 K and $5.6 \pm 0.7$ $mJ/m^2$ at 77 K, in excellent agreement with GSFE predictions (Supplementary Tables S1–S2)

$$\gamma_{\text{isf}} = \frac{\mu b^2}{8\pi d} \frac{2-\nu}{1-\nu} (1 - \frac{2\nu \cos 2\theta}{2-\nu}) \tag{7}$$

Meanwhile, the $\gamma_{usf}/\gamma_{uhcp}$ ratio increases at 77 K, suggesting a reduced energy barrier for ε partial nucleation. This restricts trailing partial dislocation and promotes ε partial nucleation, thereby enhancing ε martensite formation at 77 K compared to 298 K. Using the parameter $r$ to compare the relevant energy barriers, we find r increases from 0.39 under room–temperature tension to 0.45 under low–temperature tension. The larger $r$ at cryogenic temperature therefore indicates that martensite nucleation is energetically easier, which is fully consistent with the analysis in Section 4.2. Consequently, whereas room–temperature tension limits ε–partial nucleation, cooling facilitates their activation and drives the ε–martensitic transformation.

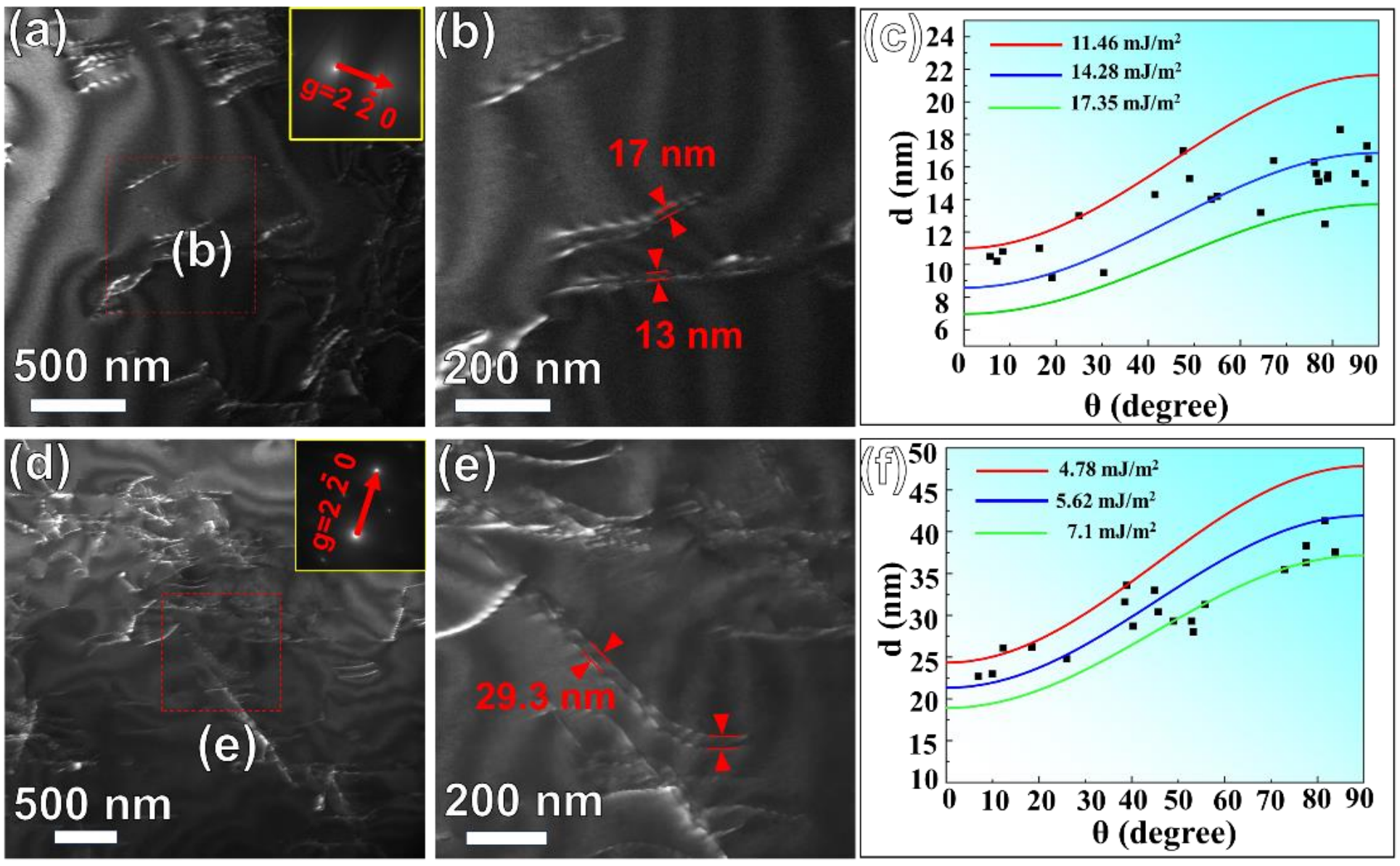

**Fig. 11.** WBDF–TEM characterization of temperature–dependent dislocation dissociation in a single crystal specimen deformed under ~2% tensile strain. Dislocation structures observed at (a) 298 K and (d) 77 K. The insert shows the corresponding diffraction vector under the two–beam imaging condition. Magnified WBDF images show full dislocation dissociation into two SPDs at (b) 298 K and (e) 77 K. Quantitative analysis of $\gamma_{isf}$ through SPD dissociation width d as a function of angle (θ) between dislocation line and total Burgers vector: (c) 298 K, (f) 77 K.

## 5. Conclusion

This work examines the effects of Schmid’s factor and deformation temperature changes on ε martensitic transformation. Tensile and compressive tests were conducted on a metastable [001] oriented CCA single crystal at 298 K and 77 K. Combining detailed microstructural analysis with GSFE calculations reveals the origins of tension–compression asymmetry and the role of temperature in ε martensite nucleation.

Mechanical tests performed in tension and compression at 298 K and 77 K reveal distinct work hardening responses across testing conditions. Microstructural analysis attributes this difference to the extent of ε martensitic transformation. Under room–temperature tension, plastic deformation occurs primarily via full dislocation slip and ISFs formation, without ε martensite. Conversely, ε martensitic transformation dominates room–temperature compression and low–temperature deformation. This competition between full slip and transformation depends critically on the relative behaviors of trailing partial and ε martensite partial dislocations.

GSFE analysis indicates a significantly lower energy barrier for trailing partial dislocations compared to ε partial dislocations during tension. Under compression, this relationship reverses. Consequently, ε martensite formation is absent in room–temperature tension but active in compression. Lowering the temperature to 77 K further reduces the ε partial barrier and promotes the ε martensitic transformation. While tensile loading at 298 K suppresses ε partial nucleation, decreasing temperature facilitates their activation and promotes ε martensitic transformation. These findings elucidate the governing mechanisms of ε martensitic transformation in metastable alloys and provide a foundation for tailoring deformation pathways and resultant mechanical properties through the strategic control of thermomechanical conditions.

## Declaration of competing interest

The authors declare that they have no known competing financial interests or personal relationships that could have appeared to influence the work reported in this paper.

## Acknowledgements

This work was funded by the financial support from the National Natural Science

Foundation of China (Grant No. 52371110 and W2521054), National Key R&D Program of China (No. 2022YFB4600700), the Open Fund of the Microscopy Science and Technology-Songshan Lake Science City (grant no. 202401204), Guangdong Basic and Applied Basic Research Foundation (2023A1515011510 and 2024B1515120036), Shenzhen Science and Technology Program (JCYJ20220530115011026 and JCYJ20230807093410021) and the Key Research and Development Project of Shanxi Province (202302050201011).

# Reference

[1] Z. Li, K.G. Pradeep, Y. Deng, D. Raabe, C.C. Tasan, Nature 534 (2016) 227–230.

[2] H. Huang, Y. Wu, J. He, H. Wang, X. Liu, K. An, W. Wu, Z. Lu, Adv. Mater. 29 (2017).

[3] X. Wang, R.R. De Vecchis, C. Li, H. Zhang, X. Hu, S. Sridar, Y. Wang, W. Chen, W. Xiong, Sci Adv 8 (2022).

[4] Z. Lyu, Z. Li, T. Sasaki, Y. Gao, K. An, Y. Chen, D. Yu, K. Hono, P.K. Liaw, Scr Mater 231 (2023) 115439.

[5] J. GILSEVILLANO, Scr Mater 60 (2009) 336–339.

[6] D. Wei, X. Li, J. Jiang, W. Heng, Y. Koizumi, W.-M. Choi, B.-J. Lee, H.S. Kim, H. Kato, A. Chiba, Scr Mater 165 (2019) 39–43.

[7] C. Tian, D. Ouyang, P. Wang, L. Zhang, C. Cai, K. Zhou, Y. Shi, Int J Plast 172 (2024) 103823.

[8] D.D.S. Silva, G. Bertoli, P. Mason, N.D.C. Neto, N. Schell, M.J. Kaufman, A.J. Clarke, F.G. Coury, C. Bolfarini, Int J Plast 187 (2025) 104285.

[9] C. Wagner, G. Laplanche, Acta Mater 244 (2023) 118541.

[10] S.F. Liu, Y. Wu, H.T. Wang, W.T. Lin, Y.Y. Shang, J.B. Liu, K. An, X.J. Liu, H. Wang, Z.P. Lu, J Alloys Compd 792 (2019) 444–455.

[11] D. Wei, W. Gong, T. Tsuru, I. Lobzenko, X. Li, S. Harjo, T. Kawasaki, H.-S. Do, J.W. Bae, C. Wagner, G. Laplanche, Y. Koizumi, H. Adachi, K. Aoyagi, A. Chiba, B.-J. Lee, H.S. Kim, H. Kato, Int J Plast 159 (2022) 103443.

[12] H. Chang, T.W. Zhang, S.G. Ma, D. Zhao, R.L. Xiong, T. Wang, Z.Q. Li, Z.H. Wang, Mater Des 197 (2021) 109202.

[13] I. Gutierrez-Urrutia, S. Zaefferer, D. Raabe, Mater. Sci. Eng. A 527 (2010) 3552–3560.

[14] I. Karaman, H. Sehitoglu, K. Gall, Y.I. Chumlyakov, H.J. Maier, Acta Mater 48 (2000) 1345–1359.

[15] I. Karaman, H. Sehitoglu, K. Gall, Y.I. Chumlyakov, Scr Mater 38 (1998) 1009–

1015.

[16] S. Picak, J. Liu, C. Hayrettin, W. Nasim, D. Canadinc, K. Xie, Y.I. Chumlyakov, I.V. Kireeva, I. Karaman, Acta Mater 181 (2019) 555–569.

[17] W. Abuzaid, H. Sehitoglu, Mater Charact 129 (2017) 288–299.

[18] I. Karaman, H. Sehitoglu, H.J. Maier, Y.I. Chumlyakov, Acta Mater 49 (2001) 3919–3933.

[19] L. Li, Z. Chen, S. Tei, Y. Matsuo, R. Chiba, H. Inui, Int J Plast 186 (2025) 104257.

[20] L. Li, Z. Chen, K. Yuge, K. Kishida, H. Inui, M. Heilmaier, E.P. George, Int J Plast 169 (2023) 103732.

[21] Z.Y. Liang, M.X. Huang, Metall. Mater. Trans. A 52 (2021) 5235–5242.

[22] Q. Zhang, S.-S. Rui, X. Ma, L. Song, F. Zhu, Y. Pei, J. Wu, Int J Plast 180 (2024) 104051.

[23] P. Yang, Q. Xie, L. Meng, H. Ding, Z. Tang, Scr Mater 55 (2006) 629–631.

[24] C.R. Weinberger, W. Cai, J Mater Chem 22 (2012) 3277.

[25] I.V. Kireeva, Yu.I. Chumlyakov, Z.V. Pobedennaya, A.V. Vyrodova, I. Karaman, Mater. Sci. Eng. A 713 (2018) 253–259.

[26] S.S. Cai, X.W. Li, N.R. Tao, J Mater Sci Technol 34 (2018) 1364–1370.

[27] I.V. Kireeva, Yu.I. Chumlyakov, Z.V. Pobedennaya, I.V. Kuksgausen, I. Karaman, Mater. Sci. Eng. A 705 (2017) 176–181.

[28] S. Mahajan, M.L. Green, D. Brasen, Metall. Trans. A 8 (1977) 283–293.

[29] D. Wei, W. Gong, T. Tsuru, T. Kawasaki, S. Harjo, B. Cai, P.K. Liaw, H. Kato, Int J Plast 158 (2022) 103417.

[30] M. Jo, Y.M. Koo, B.-J. Lee, B. Johansson, L. Vitos, S.K. Kwon, Proc. Natl. Acad. Sci. 111 (2014) 6560–6565.

[31] B.C. De Cooman, Y. Estrin, S.K. Kim, Acta Mater 142 (2018) 283–362.

[32] M. Wang, Z. Li, D. Raabe, Acta Mater 147 (2018) 236–246.

[33] G. Sun, S. Lv, Y. Zhang, L. Xiao, Y. Peng, Y. Zhu, K. Wang, J. Liu, J Mater Sci Technol 244 (2026) 80–87.

[34] T. Gao, X. Jin, J. Qiao, H. Yang, Y. Zhang, Y. Wu, J Appl Phys 129 (2021).

[35] R. Jain, V. Parameswaran, K. Biswas, N.P. Gurao, Int J Plast 166 (2023) 103633.

[36] K. Datta, R. Delhez, P.M. Bronsveld, J. Beyer, H.J.M. Geijselaers, J. Post, Acta Mater 57 (2009) 3321–3326.

[37] M. Bönisch, P. Barriobero-Vila, P.P. Dhekne, A. Stark, N. Schell, T. Ungár, G. Requena, M. Seefeldt, Int J Plast 170 (2023) 103767.

[38] Y.W. Qi, Z.P. Luo, B. Zhang, X.Y. Li, Acta Mater 286 (2025) 120691.

[39] Y.T. Chen, Y. Cai, L.Z. Chen, S.P. Zhao, J. Xu, X.H. Liu, N.B. Zhang, L. Lu, S.N. Luo, J Mater Sci 59 (2024) 6537–6550.

[40] P. Wu, Y. Zhang, L. Han, K. Gan, D. Yan, W. Wu, L. He, Z. Fu, Z. Li, Acta Mater 261 (2023) 119389.

[41] G. Laplanche, A. Kostka, C. Reinhart, J. Hunfeld, G. Eggeler, E.P. George, Acta Mater 128 (2017) 292–303.

[42] S. Plimpton, J Comput Phys 117 (1995) 1–19.

[43] Q. Zhang, R. Niu, Y. Liu, J. Jiang, F. Xu, X. Zhang, J.M. Cairney, X. An, X. Liao, H. Gao, X. Li, Nat Commun 14 (2023) 7469.

[44] A. Stukowski, Model Simul Mat Sci Eng 18 (2010) 015012.

[45] F. Zhang, Y. Ren, Z. Pei, Q. Gao, Z. Lu, B. Wang, Y. Xue, X. Cao, K. Du, Y. Yang, B. Li, X. Cheng, M. Chen, Acta Mater 276 (2024) 120150.

[46] A. Radhi, K. Behdinan, Comput Mater Sci 126 (2017) 182–190.

[47] A. Stukowski, V. V Bulatov, A. Arsenlis, Model Simul Mat Sci Eng 20 (2012) 085007.

[48] C. Niu, C.R. LaRosa, J. Miao, M.J. Mills, M. Ghazisaeidi, Nat Commun 9 (2018) 1363.

[49] J. Li, H. Chen, Q. Fang, C. Jiang, Y. Liu, P.K. Liaw, Int J Plast 133 (2020) 102819.

[50] D. Hua, X. Liu, W. Wang, Q. Zhou, Q. Xia, S. Li, J. Shi, H. Wang, J Mater Sci Technol 140 (2023) 19–32.

[51] I. Salehinia, D.F. Bahr, Int J Plast 52 (2014) 133–146.

[52] M.J. Lai, Y.J. Li, L. Lillpopp, D. Ponge, S. Will, D. Raabe, Acta Mater 155 (2018) 222–235.

[53] H. Van Swygenhoven, P.M. Derlet, A.G. Frøseth, Nat Mater 3 (2004) 399–403.

[54] J.A. Zimmerman, H. Gao, F.F. Abraham, Model Simul Mat Sci Eng 8 (2000) 103–115.

[55] H. Van Swygenhoven, P.M. Derlet, A.G. Frøseth, Nat Mater 3 (2004) 399–403.

[56] B.Q. Li, M.L. Sui, S.X. Mao, J Mater Sci Technol 27 (2011) 97–100.

[57] L. Chang, C.-Y. Zhou, L.-L. Wen, J. Li, X.-H. He, Comput Mater Sci 128 (2017) 348–358.

[58] M.A. Tschopp, G.J. Tucker, D.L. McDowell, Comput Mater Sci 44 (2008) 351–362.

[59] H. Xie, T. Yu, F. Yin, Mater. Sci. Eng. A 604 (2014) 142–147.

[60] E. Aerts, P. Delavignette, R. Siems, S. Amelinckx, J Appl Phys 33 (1962) 3078–3080.

[61] X.D. Xu, P. Liu, Z. Tang, A. Hirata, S.X. Song, T.G. Nieh, P.K. Liaw, C.T. Liu, M.W. Chen, Acta Mater 144 (2018) 107–115.

[62] B. Mahato, S.K. Shee, T. Sahu, S. Ghosh Chowdhury, P. Sahu, D.A. Porter, L.P. Karjalainen, Acta Mater 86 (2015) 69–79.